# Identifying Sources of Predictability for Coastal Sea Surface Height using a High-Resolution Climate Model and Probabilistic Machine Learning

**Laura Thapa[a], Marybeth Arcodia[a,b,c], Mu-Ting Chien[e], Dillon Amaya[f], Elizabeth A. Barnes[a,d,e]**

[a]Department of Atmospheric Science, Colorado State University, Fort Collins, CO

[b]Department of Atmospheric Sciences, University of Miami, Miami, FL

[c]Frost Institute for Data Science & Computing, Miami, FL

[d]Faculty of Computing & Data Sciences, Boston University, Boston, MA

[e]Department of Earth & Environment, Boston University, Boston, MA

[f]Department of Marine, Earth and Atmospheric Sciences, North Carolina State University, Raleigh, NC

Corresponding author: Laura Thapa, laura.thapa@colostate.edu

## Key Points

1. We find forecasts of opportunity for Week 3 sea level in the California current system. The northern region in summer shows high skill.

2. Seasonal-to-decadal variability enhances sea level predictability via cooling the ocean and forcing pressure anomalies.

   Summertime tropical intraseasonal oscillation enhances sea level predictability for via forcing of atmospheric Rossby waves.

## Abstract

Subseasonal-to-seasonal variability of coastal sea level is forced by internal climate variability and sets the stage for extreme sea level events. We use convolutional neural networks and high resolution climate simulations to predict probability distributions and forecasts of opportunity (FOO) for sea level across the California Current System (CCS) at Week 3. In the north, CCS FOO are concentrated in the summer months and are up to 50% more skillful than all predictions; in the south CCS, FOO occur throughout the calendar year and are marginally more skillful. Predictability in the north is enhanced under negative PDO and El Niño respectively, which set background conditions for Week 3 predictions. Phases 8/1 and 4/5 of the Boreal Summer Intraseasonal Oscillation are identified as FOO for the north CCS. Proposed mechanisms for enhanced predictability include thermodynamic expansion of seawater, vertical gradients in ocean buoyancy, and tropical deep convection.

## Plain Language Summary

In this study, we used machine learning to understand when coastal sea level is predictable three weeks in advance. The models use global maps of surface weather conditions to project sea level anomalies along the California Current System. For each day and for each location, the models predict a distribution of potential sea level values, and these predictions are more skillful than predicting the range of past events (climatology). Confident predictions (narrowest distribution spread) are also more accurate than all predictions, indicating that the models can detect periods when sea level is predictable. We also analyze the state of the climate system during these more predictable periods. Ocean temperatures in the northeastern Pacific (which change periodically every 2-10 years) and storm systems in the western equatorial Pacific (which traverse the region every few months) can coalesce into periods where a probabilistic three-week sealevel outlook is reliable.

# 1. Introduction

Global mean sea level is unambiguously rising (e.g. Hamlington et al., 2024; Church and White 2011) and putting more communities in danger of coastal inundation, nuisance flooding, and storm surge (Cosby et al., 2024; Sweet et al., 2018; Tebaldi et al., 2012). However, regional sea level changes are non-uniform (Kopp et al., 2015) and subject to natural modes of earth system variability (Sweet et al., 2017). One such region is the California Current System (CCS), an upwelling environment directly connected to the centers of action for dominant modes of natural variability (e.g. Jacox et al., 2023). On seasonal-to-decadal timescales, sea level in the CCS varies coherently (Alexander et al., 2025) and in phase (Oelsmann et al 2024) with the El Niño-Southern Oscillation (ENSO; Bjerknes 1969) and the Pacific Decadal Oscillation (PDO; Mantua et al, 1997) via teleconnections that may increase or decrease sea level locally (e.g. Hamlington et al., 2015; Lowe et al., 2021; Arcodia et al., 2024).

On subseasonal-to-seasonal (S2S; 2 weeks-3 months) timescales, sea level variability is less coherent across the CCS (Alexander et al., 2024) and more difficult to predict (Vitart et al., 2017). At this scale, weather-scale variability is smoothed out and climate modes like ENSO and the PDO exist as somewhat constant background states. To overcome the S2S prediction gap generally, recent research has suggested identifying forecasts of opportunity (FOO), or certain climate states which lead to more accurate predictions (e.g., Mariotti et al., 2020; Arcodia et al., 2025; Mayer and Barnes, 2021; Amaya et al. 2022). In the CCS, tropical intraseasonal oscillations (ISO), like the Madden-Julian Oscillation (MJO; Madden & Julian, 1972; Zhang, 2005), and the Boreal Summer Intraseasonal Oscillation (BSISO; Kikuchi et al., 2021), are promising FOO on S2S timescales (Amaya et al., 2022, 2026; Arcodia et al., 2024; Jacox et al., 2023). Mechanistically, we expect tropical ISO to trigger atmospheric Rossby and oceanic Kelvin waves, both of which may impact coastal sea level and its variability at remote locations (e.g., Tseng et al 2018, 2019; Jacobson and Seager 2025; Amaya et al., 2022). Tropical ISO may co-occur with, or be forced by, favorable climate states set up by lower frequency climate modes like PDO or ENSO.

We build on previous work using neural networks for short range to S2S forecasting of sea level and storm surge (Brettin et al., 2025; Bellinghausen et al., 2024; Bruneau et al., 2020; Tiggeloven et al., 2021). Using a high-resolution climate simulation, we train a convolutional neural network (CNN) to make probabilistic Week 3 predictions of sea surface height anomalies in the CCS and to identify FOO. Periods where the CNNs produce confident (i.e. low spread) and correct (i.e. low error) probability distributions of sea level are defined as FOO (Arcodia et al., 2025; Davenport et al., 2024; Barnes et al., 2023; Mayer & Barnes, 2021). Additionally, we investigate how the PDO, ENSO, and tropical ISO influence CNN forecasts of opportunity and discuss physical mechanisms explaining enhanced predictability. We solidify the role of ENSO and PDO in regulating sea level background states and identify the BSISO as a new forecast of opportunity for summertime sea level in the northern CCS.

## 2. Data and Methods

### *2.1 MESACLIP Data and Preprocessing*

This work utilizes the MESoscale Atmosphere-Ocean Interactions in Seasonal-to-Decadal CLImate Prediction (MESACLIP; Chang et al., 2020) preindustrial control simulation, a high resolution (0.1-degree ocean, 0.25-degree atmosphere) version of the Community Earth

System Model version 1.3 using pre-1850 climate forcings. We extract daily-mean variables to train the CNN and to compute climate indices: sea surface temperature (SST), sea level pressure (PSL), precipitation (PRECT), zonal and meridional wind stress (TAUX, TAUY), and sea surface height (SSH). MESACLIP SSH values do not include the inverse barometer effect, so a correction is applied to both the CNN input fields (i.e. maps) and output SSH values (i.e. vector of coastal grid cells) to account for sea level changes associated with PSL anomalies (Albers et al. 2026; Brettin et al., 2025).

We prepare MESACLIP data following Thapa et al., (2026). First, a consecutive 36/8/8 year train/validation/test split is applied to the 52-year simulation period. A 52-year daily climatology smoothed with a 28-day running mean at each grid point is removed, and the resulting anomalies are 2-week backwards averaged. SSH anomalies are regridded to 1-degree and other variables are gridded to 2.5-degrees to reduce memory load during training. Although we coarsen MESCACLIP output, the model’s native high-resolution yields a more realistic mean state in the CCS, even at lower resolutions (Amaya et al., 2026). SSH is given at a finer resolution to give the CNN a chance to detect small oncoming disturbances in the Pacific basin (e.g., Rossby and Kelvin waves; Tseng et al 2018, 2019; Amaya et al., 2022) in addition to large scale climate features (e.g., ENSO warm pool). CNN inputs are scaled by constants to set the range of anomalies roughly between -1 and 1 while preserving spatial gradients (Figure S1). The target variable – Week 3 mean SSH anomaly in the CCS – is kept at the native 0.1-degree MESACLIP resolution and smoothed using a 7-day forward running mean.

### *2.2 Convolutional Neural Network Architecture and Forecasts of Opportunity*

We use CNNs to predict probability distributions of Week 3 SSH in the CCS using global inputs. Week 3 was chosen to leverage the lifetimes of MJO/BSISO phases (Tseng et al., 2018, 2020), and a preindustrial control simulation was chosen to isolate natural climate variability (Chang et al., 2020). Alexander et al., (2025) noted the spatial decorrelation between the southern and northern CCS on S2S timescales, and this motivates investigation of whether the CNN approach should predict the whole coast simultaneously. Thapa et al., (2026) indicates that efficient and skillful Week 3 SSH predictions can be obtained by partitioning the CCS MESACLIP gridpoints into 17 clusters defined by physical distance and SSH covariability on S2S timescales (Figure 1g, colored dots). For each cluster, a CNN is trained to predict the parameters of a sinh-arcsinh-normal distribution (SHASH, Barnes et al., 2023) of Week 3 SSH for the gridpoints in that cluster, using global maps of the input variables. SHASH curves are defined by four parameters: position ($\mu$), spread ($\sigma$), skew ($\gamma$), and tailweight ($\tau=1$, Figure S2). Each CNN output is an Nx4 matrix, where N is the cluster size. Each CNN is trained over ten sets of hyperparameters (Table S1; see Thapa et al (2026) for a detailed evaluation of the hyperparameter sweep). The validation set is used to determine early stopping, which occurs if validation loss increases for more than 50 consecutive training epochs.

We assess model skill using the Continuous Ranked Probability Score (CRPS; Hersbach, 2000). CRPS assesses how well a SHASH’s cumulative distribution function represents the true value expressed as a stepfunction; low values of CRPS indicate skillful SHASH predictions. We use CRPS to compare the skill of the CNN over all test samples with the skill of climatology and the FOO. FOO are the 20% of predicted SHASHs with the narrowest interquartile range, at the location where the model was evaluated. We expect the average CRPS of the FOO to be lower than the average CRPS of the entire test set if the FOO actually are predictable periods of Week 3 SSH.

### *2.3 Climate Indices and Stratified Analysis*

To understand how climate modes influence predictability, we compute climate indices for the PDO, ENSO, and tropical ISO. Following Mantua et al., (1997), the PDO index is defined as the standardized first principal component time series of 90-day backward smoothed SST anomalies in the north Pacific (20N-70N, 110E-250E). The PDO is neutral when the index is between +/- 0.5 and positive or negative outside this range. We compute the NINO3.4 index following Barnston et al., (1997) by standardizing the 5-month running mean SST anomalies in the NINO34 region (5N-5S, 170W-120W). El Niño is defined by NINO34 >0.4 and La Niña is defined by NINO34 <-0.4, for at least 6 months respectively. To track tropical ISO (Kikuchi, 2021; Madden & Julian, 1972), we compute the Outgoing Longwave Radiation (OLR) MJO index (OMI; Kiladis et al., 2014) using all-season PRECT as a proxy for convective activity. The OMI is computed using 20-96 day bandpassed tropical (20S-20N) precipitation data. Filtered precipitation is projected onto the first two empirical orthogonal functions (Figure S1) to produce two standardized principal component time series which are used to compute the magnitude and phase of tropical convective activity. Tropical ISO are active when the OMI has magnitude greater than 1 (Wheeler and Hendon 2004), and BSISO from MJO are distinguished by season.

Finally, we stratify the frequency of FOO by phase of climate modes. Indices are assigned to each prediction based on the initialization time, and FOO frequency is determined per climate mode bin for groups of points (north and south of 34.5N). FOO frequencies are reported over joint bins for PDO and ENSO phases (Figure 3) and binned by only the OMI-derived phase for tropical ISO (Figure 4). The 95% confidence interval of the per-bin FOO frequency $p$ is reported as $1.96 * \sqrt{p(1-p)/n}$

## 3. Results

### *3.1 CNN Skill and FOO in Testing Period*

CRPS (Figure 1a,b) over the MESACLIP test set reveals that CNNs skillfully predict Week 3 SSH anomalies and identify confident and correct forecast windows (FOO). On average, the CNNs produce better forecasts (lower CRPS) over all test set samples than the climatology baseline (Figure 1a, black and orange dotted lines), with improvements up to 30% (Figure 1b, orange dotted line). CRPS is spatially variable, with a strong north-south gradient and highest values (lowest skill) in the northernmost part of the domain (Figure 1a, dashed orange and black lines). CRPS follows the standard deviation of the MESACLIP SSH test set values (Figure 1a, dashed blue line), which increases sharply around 35N (Point Conception). This suggests two general regimes of variability at play along the Pacific coast, consistent with the strong wind forcing in the northern CCS (nCCS) and oceanic teleconnections dominating the southern CCS (sCCS; Alexander et al., 2025; Jacox et al., 2023). The distinction between the nCCS and sCCS is also evident in the FOO CRPS (Figure 1a, solid orange line) and the percent improvement of FOO over all predictions (Figure 1b, solid orange line): percent improvement are between 30 to 50% for the nCCS and between -10 to 10% for the sCCS.

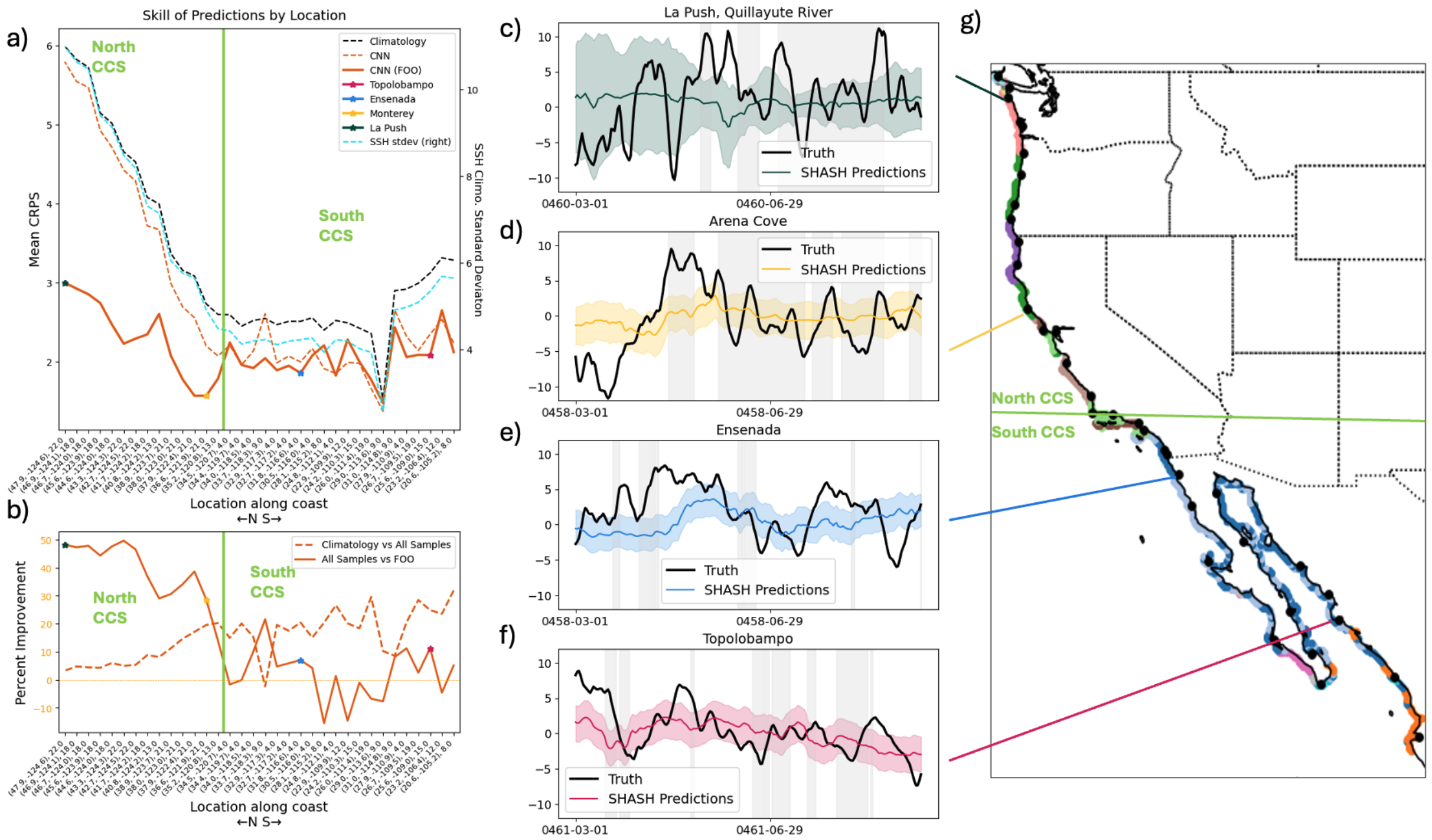

**Figure 1. Week 3 CNN Skill and Representative Predictions.** a) The left axis shows CRPS for climatology (dotted black), the CNN over all samples (dashed orange), and the CNN FOO (solid orange); the right axis shows climatological standard deviation of SSH (dashed blue). b) shows percent improvement for CNN all samples over climatology (dotted orange) and for CNN FOO over CNN all samples (solid orange). c)-f) show sample predictions of SHASH mean and interquartile range (solid color lines and shading) and target values (solid black) time series for 2-month subsets of the test set period, with gray bars highlighting FOO periods. g) shows the map of the CCS as well as locations in the CCS where the sample predictions are chosen. Adapted from Thapa et al., Variations

Example time series of SHASH predictions (Figure 1c-f) for four locations along the coast demonstrate the north-south gradient in FOO skill (Figure 1b). In the nCCS (Figure 1c,d), the mean of the predicted SHASHes do not vary substantially in time, and they vary even less for the FOO cases (Figure 1c,d, gray bars; Figure S4a). In the sCCS (Figure 1e,f), the predicted means covary slightly with the true SSH values. The spread of the predicted SHASH (Figure 1c-f, shading) tends to increase northward along the CCS for all predictions and FOO. However, in the nCCS, the predicted spread for FOO is substantially reduced (Figure 1c-d, Figure S4b green and yellow boxes) compared to all predictions while in the sCCS the spread of FOO predictions does not substantially reduce predicted spread (Figure 1e-f, Figure S4b cyan and magenta boxes). This indicates that the CNN may reliably constrain Week 3 SSH uncertainty under certain conditions (i.e., identify FOO) in the nCCS specifically, and following sections will explore the occurrence and nonstationarity of the FOO in more detail.

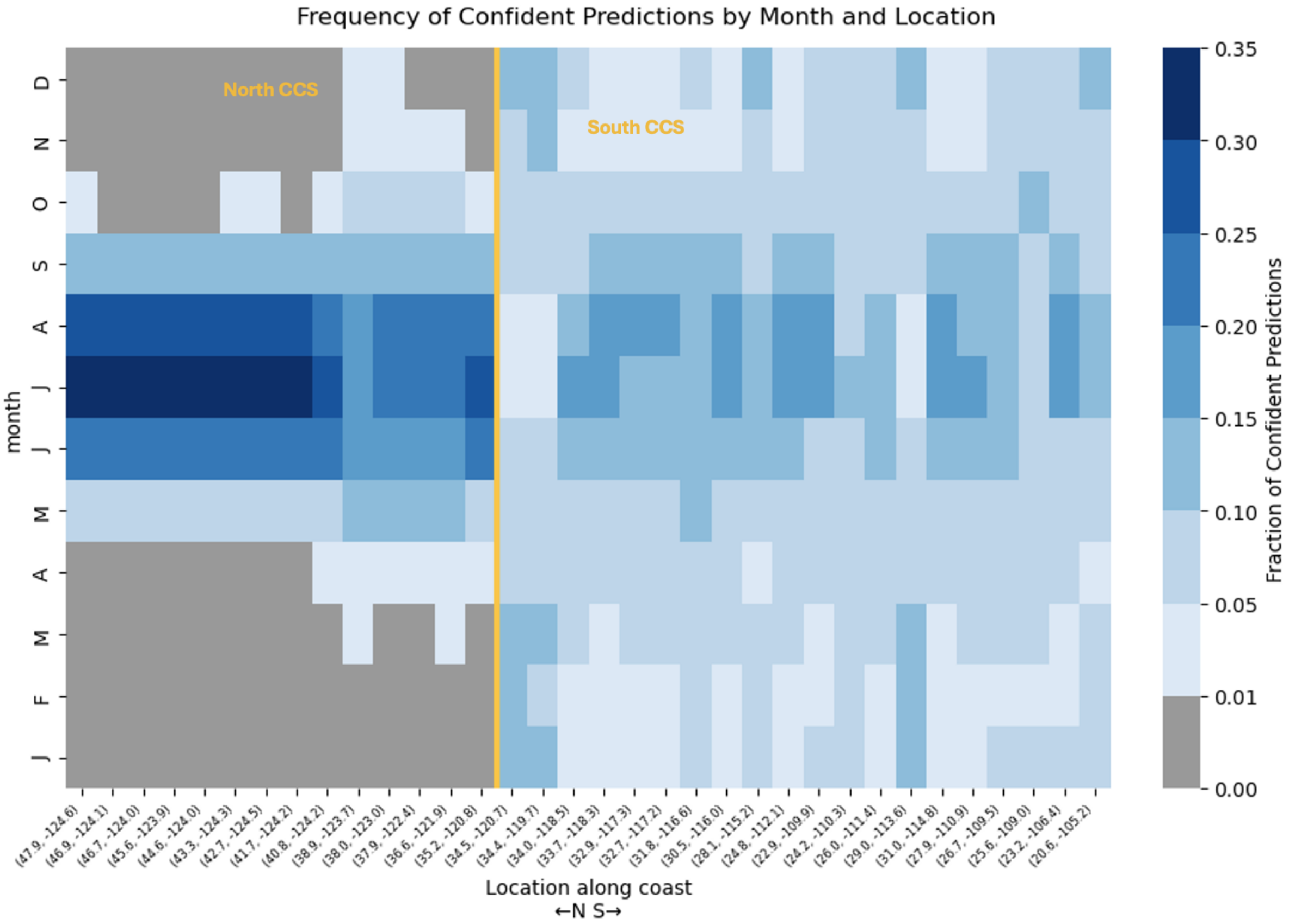

**Figure 2. Forecast of opportunity seasonal frequency.** Frequency of FOO across months of the year (y axis) and locations along the coast (x-axis). As in Figure 1, green vertical lines and text denote regions of the California current system, and location (x-axis) goes from north on the left to south on the right. Adapted from Thapa et al., Variations

### *3.2 Investigating FOO Over Full MESACLIP Period*

The remainder of the analysis will discuss FOO over the full MESACLIP period (training, validation, and test sets) to increase sample size and to reduce noise. Using the full MESACLIP period increases total samples to ~19k and the amount of FOO to ~4k, up from the ~3k total samples and ~600 FOO from the test set. Generally, these results agree with the analysis done only on the test set (Figures S3-S10).

Figure 2 (Figure S5) highlights the seasonality of FOO as a function of location along the coast. In the nCCS, FOO are concentrated almost exclusively in the summer months. In the sCCS, there is a tendency for FOO to occur more frequently in the summer, but FOO do occur throughout the year. Higher FOO skill appears associated with summertime forecasts in the nCCS. Next, we turn our attention to the climate modes active during periods of enhanced predictability as defined by the CNN-identified-FOO.

We next investigate how FOO relate to two low frequency modes of climate variability: PDO and ENSO (Figure 3). ENSO variability is embedded in the PDO variability (Figure S6), so the two modes may be in or out of phase with each other. The training and testing sets (Figure S7a,b; S9a,b) better sample the combinations of PDO and ENSO phase than the validation set (Figure S8a,b); results are robust where PDO/ENSO phases are not undersampled (Figure S7-S9 c,d). Under neutral ENSO conditions, positive PDO reduces predictability across the CCS, as evidenced by the FOO rate being lower than the expected 20% (Figure 3a, b 16-18%). Negative PDO co-occurs with enhanced predictability of FOO, but only in the sCCS (Figure 3a, 24% FOO rate). PDO phase can also influence the predicted FOO anomalies, with a tendency towards negative anomalies under negative PDO and positive anomalies under positive PDO. This relationship is strongest in the nCCS (Figure 3c).

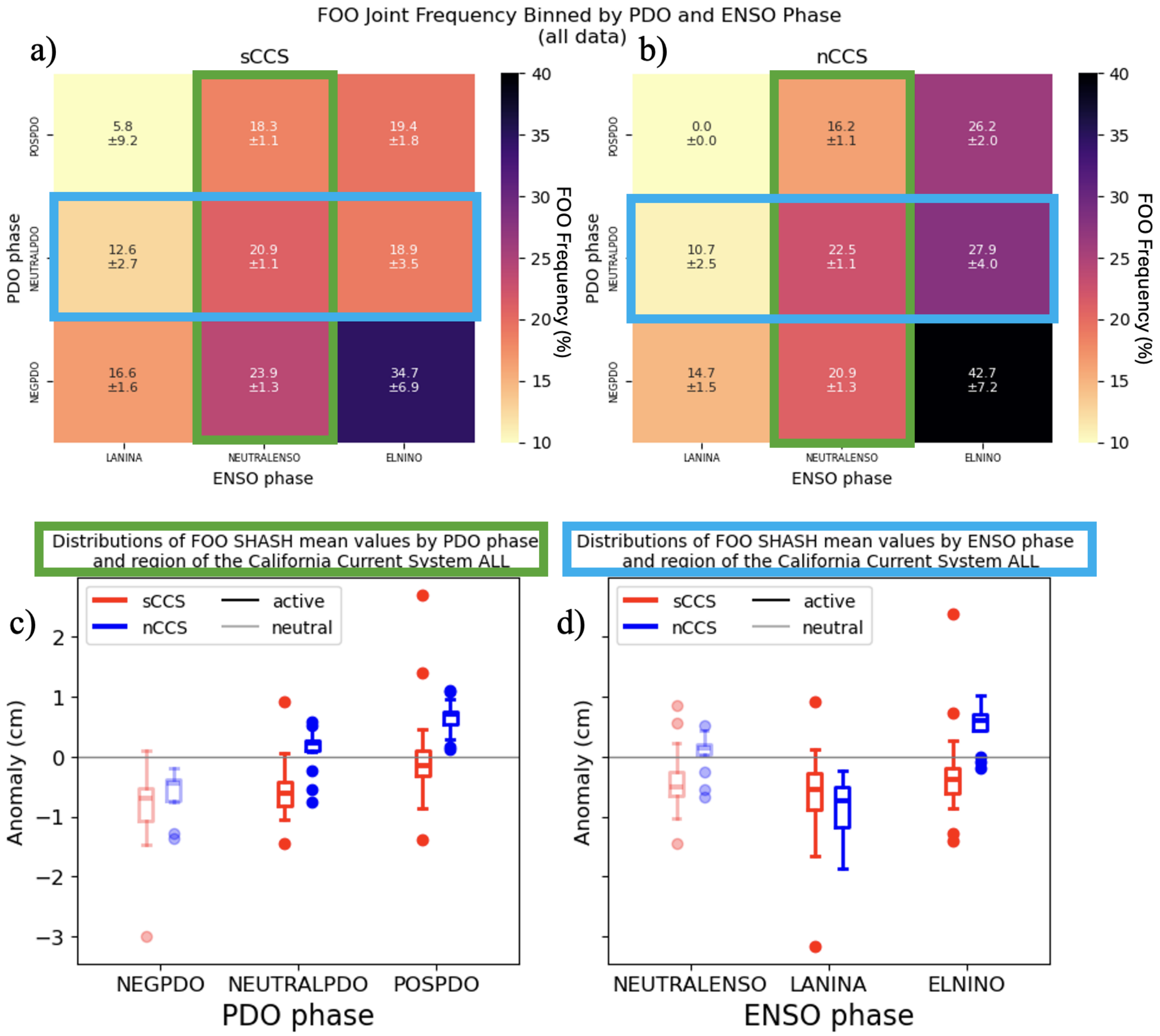

**Figure 3. FOO frequency and mean anomaly binned by PDO and ENSO phase.** a-b) show joint FOO frequency $p$ and 95% confidence interval of FOO frequency binned by PDO phase (rows) and ENSO phase (columns) computed over the full MESACLIP period point by point then averaged over all points in the a) sCCS, b) nCCS. Blue and green boxes show neutral PDO and ENSO, respectively. c-d) show time mean SHASH anomalies binned by location (red for sCCs and blue for nCCS) and c) PDO phase under neutral ENSO and d) ENSO phase under neutral PDO. Adapted from Thapa et al., Variations

Under neutral PDO conditions, La Niña suppresses FOO occurrence consistently along the CCS (Figure 3a,b 11-12%), and El Niño enhances FOO occurrence in the nCCS only. The phases of ENSO are also correlated with the predicted anomalies, with positive anomalies under El Niño and negative anomalies under La Niña in the nCCS. In the nCCS, most FOO occur during the summer. While ENSO teleconnections tend to be at their strongest during winter, there is evidence that substantial ENSO impacts may persist into summer months (e.g. Jong et al., 2020; Wang et al., 2007).

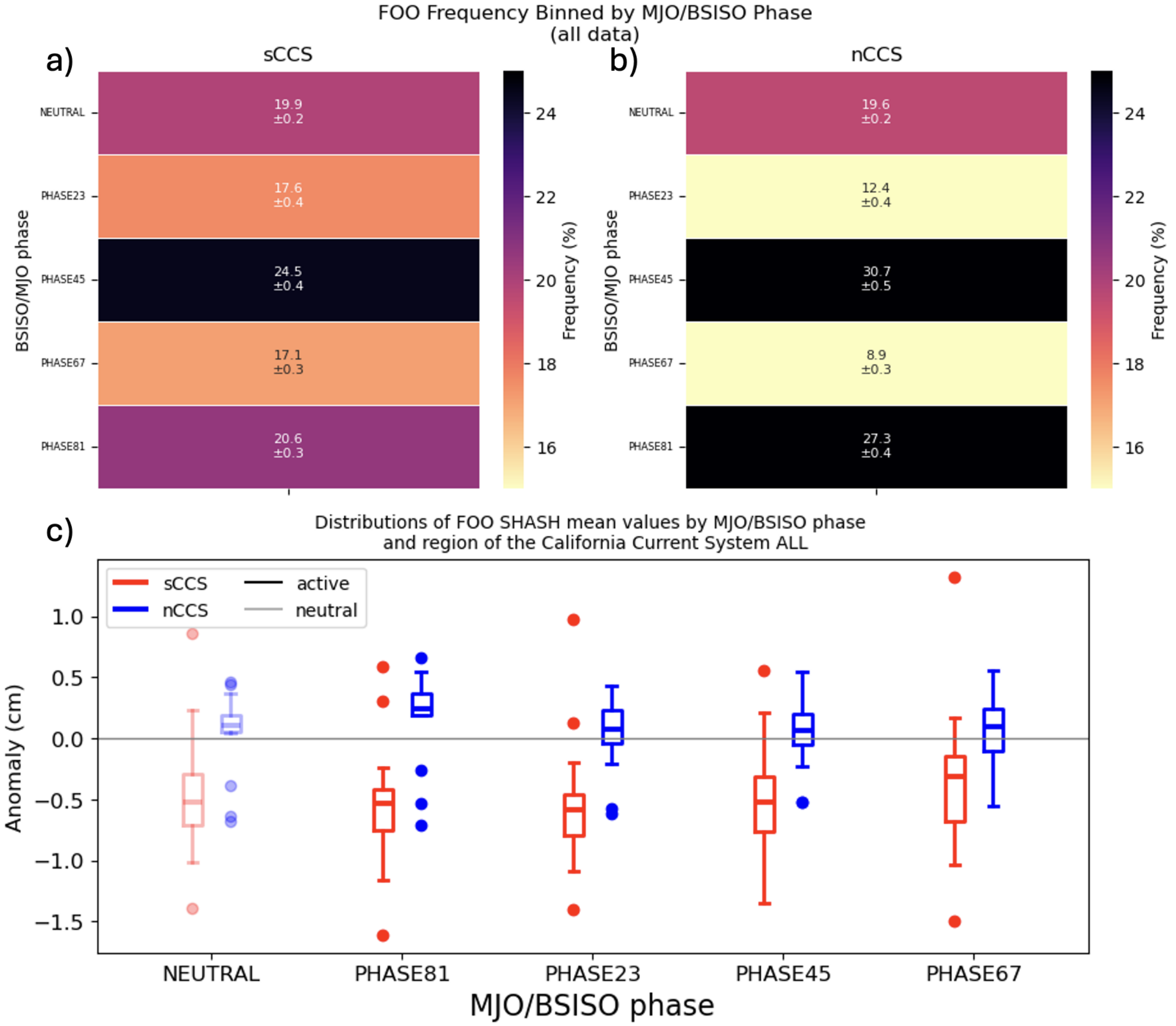

**Figure 4. FOO frequency and mean anomaly binned by tropical ISO phase.** a-b) show frequency $p$ and 95% confidence interval of FOO binned by ISO phase phase (rows) computed over the full MESACLIP period point by point then averaged over all points in the a) sCCS, b) nCCS. c) shows time mean SHASH anomalies binned by location (red for sCCs and blue for nCCS) and MJO/BSISO phase. Adapted from Thapa et al., Variations

Sea level predictability is also influenced by tropical ISO, like BSISO and MJO, embedded in the background set by ENSO and the PDO. The seasonality of FOO (Figure 2) suggests that the BSISO could influence the occurrence of FOO in the nCCS, and the BSISO and MJO could influence the occurrence of FOO in the sCCS (e.g. Kikuchi et al., 2012). Indeed, the frequency of FOO in the nCCS is shown to be dependent on the phase of the BSISO, with FOO favored in phases 8/1 and 4/5, and FOO suppressed in phases 2/3 and 6/7 (Figure 4b, S10b, S11b, S112b). In the nCCS, predicted anomalies respond most strongly to the BSISO phases, with a strong positive peak at phase 8/1 (Figure 4c, less robust across train/val/test separately: S10c, S11c, S12c). FOO frequency enhancement is absent in the sCCS during phase 8/1 (Figure 4a, S10a, S11a, S12a), and predicted anomalies vary less with ISO phase in this region. In the nCCS FOO occur exclusively in the summer (Figure 2), so we propose BSISO phases 4/5 and 8/1 as an indicator of state dependent predictability for this region.

## 4. Proposed Mechanisms for Predictability

CNN reliably learns how several modes of climate variability impact sea level in the CCS at Week 3, so we hypothesize some physical mechanisms governing enhanced predictability. First, the FOO anomalies align with what is expected for sea level response to the PDO and ENSO, implying that the CNN can capture the background state within which S2S variability occurs (Figure 3c,d). The PDO is an oscillation of SST intersecting the CCS, and FOO anomalies are consistent with the thermal expansion of seawater under positive PDO and PDO-related wind stress and upwelling (Bromirski et al., 2011). The relationship between PDO phase and predicted anomaly gets stronger as one moves north along the coast (Figure 3c), suggesting that PDO atmospheric teleconnections also impact the nCCS (Jacobson and Seager 2025). Finally, FOO frequencies tend to be imbalanced: lower under positive PDO and higher under negative PDO (Figure 3a). One way to explain this is that the warm phase of the PDO results in a more strongly stratified upper ocean (Somavilla et al., 2026) which can drive stronger ocean eddies (Cordero Quirós et al, 2022) that muddy the PDO thermal and teleconnection signals on S2S timescales.

FOO anomalies vary in phase with ENSO, La Niña suppresses predictability across the CCS, and El Niño enhances predictability in the nCCS (Figure 3a, b, d). Predicted FOO anomalies increase with NINO34, but this behavior only appears in the nCCS (Figure 3d). The seasonality of FOO (Figure 2) places most nCCS predictability in the summer months. During El Niño summers this region is impacted by a broad low-pressure system extending across the north Pacific and intersecting the nCCS with its edges just intersecting the sCCS (Wang et al., 2007). This low-pressure system raises sea level via the inverse barometer effect, leading to a predictable positive anomaly in the nCCS. On the other hand, the impacts of La Niña summers in the CCS are harder to predict (Figure 3b), perhaps due to the persistence of some La Niña events and not others (Jong et al., 2020; Xie et al., 2009), the location of ENSO maximum temperature anomalies (Capatondi et aal, 2015, and the biennial oscillation of ENSO decoupling the nCCS and sCCS (Hamlington et al., 2015).

Finally, we propose the tropical ISO, particularly the BSISO in summer months, as a source of predictability for Week 3 SSH along the CCS. First, FOO in the nCCS are substantially more skillful than all predictions (Figure 1b, solid orange line), occur exclusively during the summer months (Figure 2), and are enhanced or suppressed in frequency as a function of BSISO phase pairs (Figure 3b). Previous work shows that the MJO triggers Rossby waves which propagate across the Pacific (e.g. Moon et al., 2013) by Week 3 after initial convection (Tseng, Barnes, et al., 2019; Tseng, Maloney, et al., 2019). Phases 8/1 and 4/5 of the MJO may trigger pressure anomalies intersecting the nCCS around 2 weeks later (Arcodia et al., 2024), and BSISO convection creates similar teleconnection patterns (Kikuchi 2021). Therefore, we conclude that at Week 3, pressure anomalies generated by Rossby wavetrains and BSISO convection intersect the U.S. West Coast and enhance or suppress sea level through the inverse barometer effect.

One caveat to this discussion lies in the CNN's ability to track oceanic teleconnections. Convection around the Maritime Continent from ENSO and tropical ISO force equatorial oceanic Kelvin waves which become coastally trapped waves at the coasts of the Americas, and previous work indicates that these waves might influence SSH predictability in the sCCS (Alexander et al., 2025; Jacox et al., 2023). However, FOO in the sCCS are only marginally more skillful than all predictions (Figure 1b,e,f) and lack sensitivity to tropical ISO or ENSO phase (Figure 3a,d). Regridding SSH to1-degree reduces memory load, but this step could smooth out coastally trapped waves. This may explain why ENSO and tropical ISO’s impact on predictability is weaker in the sCCS, since the region tends to be dominated by oceanic variability and coastally trapped waves (Alexander et al., 2025; Jacox et al., 2023).

## 5. Conclusions

Here we developed a machine learning-based pipeline to understand sources of state dependent predictability of sea level in the California Current System (CCS) relevant for S2S forecasting. Using convolutional neural networks (CNN), we produced reliable forecasts of Week 3 sea surface height (SSH), and we determined that the northern CCS (nCCS) region in summertime contained confident predictions which were substantially more skillful than all predictions (FOO). FOO align with modes of climate variability including the seasonal-to-decadal PDO and ENSO and the S2S-varying BSISO. Our framework identified the following conditions of state-dependent predictability for the summertime nCCS: PDO, El Niño, and Phases 8/1 and 4/5 of BSISO. During FOO periods, the anomalies predicted by the CNN tended to be related to atmospheric and oceanic teleconnections as well as direct temperature effects on sea level (PDO). Crucially, we find that the BSISO likely contrubutes to the enhanced predictability of sea level in the nCCS in the summer, as the BSISO phases with higher occurrence of FOO correspond to phases which trigger Rossby waves which impact the CCS on S2S timescales (Tseng, Barnes, et al., 2019; Tseng, Maloney, et al., 2019; Arcodia et al., 2024; Amaya et al, 2022).

Here we discussed how subseasonal (BSISO/MJO) and interannual-to-decadal (PDO, ENSO) climate modes may coalesce into periods where sea level in the CCS is more predictable. The CCS is adjacent to the centers of action for these climate modes, so these results may not be generalizable to other regions like the Gulf Stream. Future work considering S2S predictions for other coastlines should consider summertime tropical convection as a source of predictability for sea level.

## 6. Data Availability

Code to generate figures and perform analysis presented here can be found on GitHub in the following repository: https://github.com/lthapa42/sea_level_results.git. Hyperparameter evaluation, clustering, and feature preprocessing can be found here: https://github.com/lthapa42/digestible_pieces_lessons_learned.git Raw MESACLIP data may be found at https://gdex.ucar.edu/datasets/d651029/#.

*Geophysical Research Letters*

Supporting Information for

# Identifying Sources of Predictability for Coastal Sea Surface Height using a High-Resolution Climate Model and Probabilistic Machine Learning

**Laura Thapa[a], Marybeth Arcodia[a,b,c], Mu-Ting Chien[e], Dillon Amaya[f], Elizabeth A. Barnes[a,d,e]**

[a]Department of Atmospheric Science, Colorado State University, Fort Collins, CO

[b]Department of Atmospheric Sciences, University of Miami, Miami, FL

[c]Frost Institute for Data Science & Computing, Miami, FL

[d]Faculty of Computing & Data Sciences, Boston University, Boston, MA

[e]Department of Earth & Environment, Boston University, Boston, MA

[f]Department of Marine, Earth and Atmospheric Sciences, North Carolina State University, Raleigh, NC

Corresponding author: Laura Thapa, laura.thapa@colostate.edu

## Contents of this file

Figures S1 to S12
Table S1

## Introduction

All supplementary figures are produced using MESACLIP data and the trained CNN, as described in the main text.

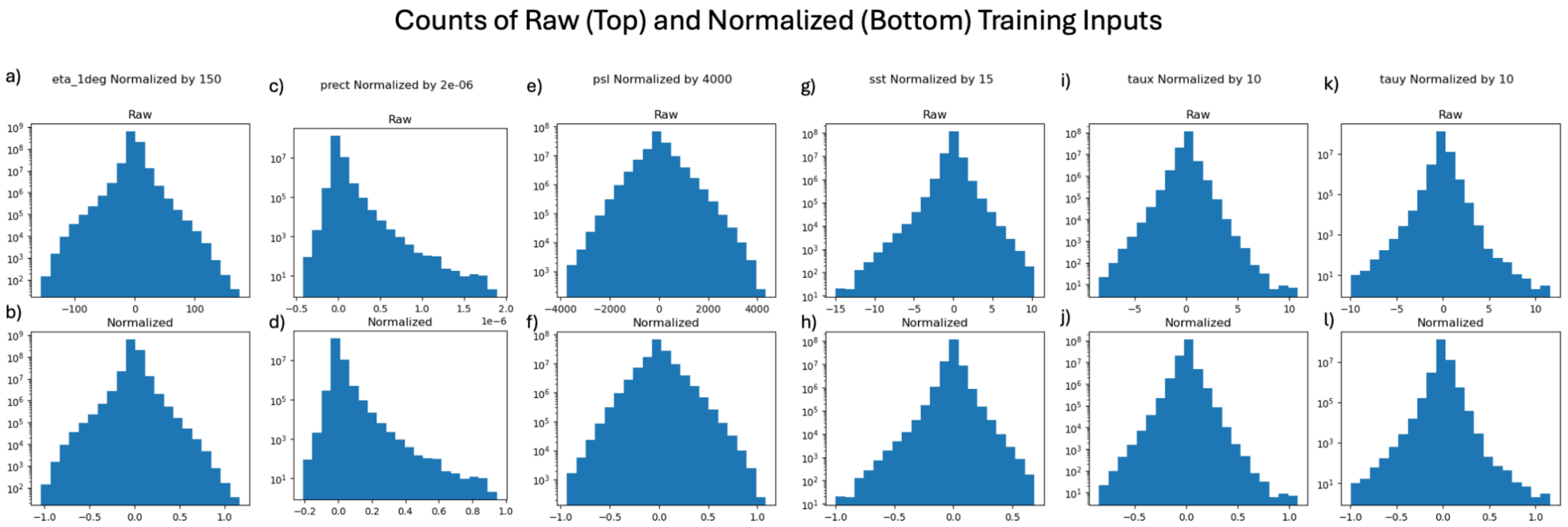

**Figure S1. Counts of Raw and Normalized Training Inputs.** Histograms of the six training inputs: sea surface height (SSH; a,b), precipitation (PRECT; c,d), sea level pressure (PSL; e,f), sea surface temperature (SST; g,h), and zonal and meridional wind stress (TAUX; i,j, TAUY; k,l), before (top row) and after (bottom row) normalization. Normalization constants are in the title of each column.

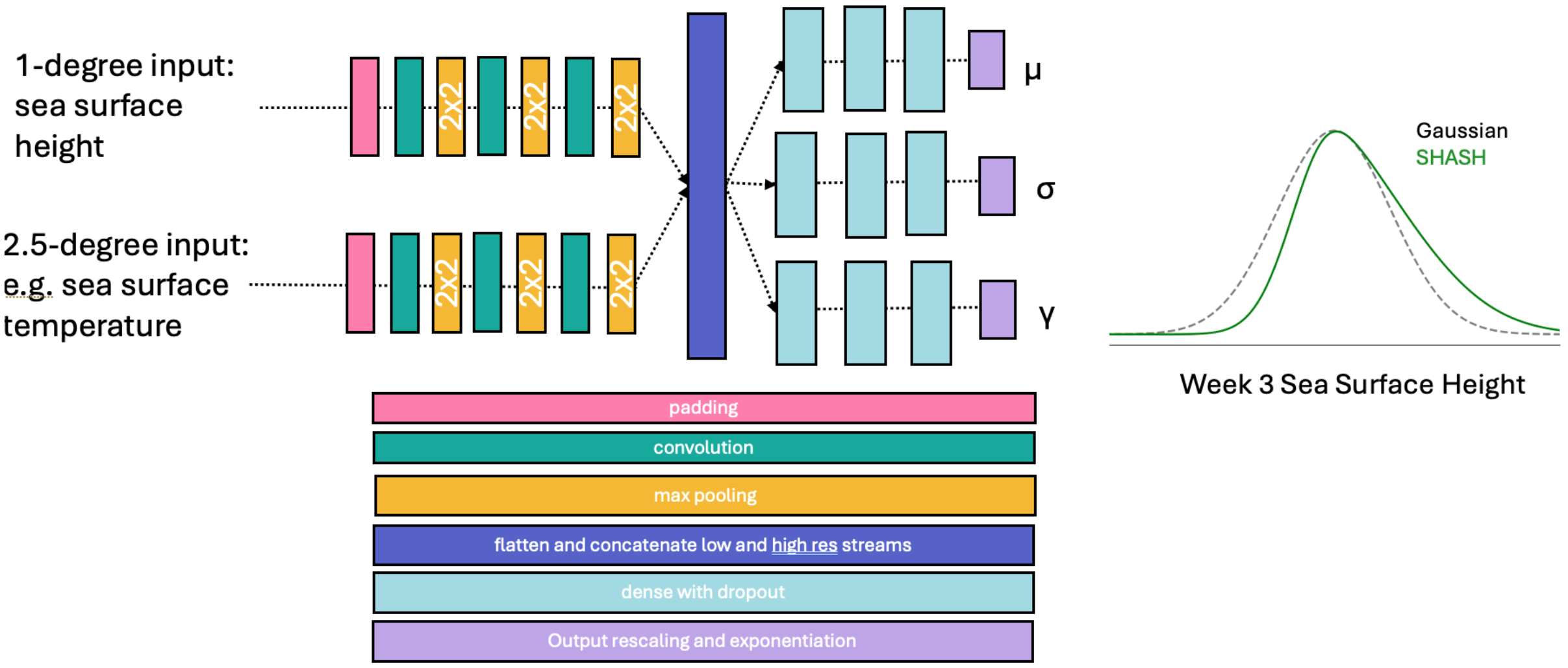

**Figure S2. CNN Architecture.** Two channels of input (high resolution SSH and low resolution PRECT, SST, PSL, TAUX, and TAUY) are passed through padding (pink) convolution (teal) and pooling (yellow) separately. The two channels are then concatented post convolution (dark blue) and then the concatenated data is passed through three dense layers (with dropout; cyan) before the SHASH parameters are rescaled (lavender).

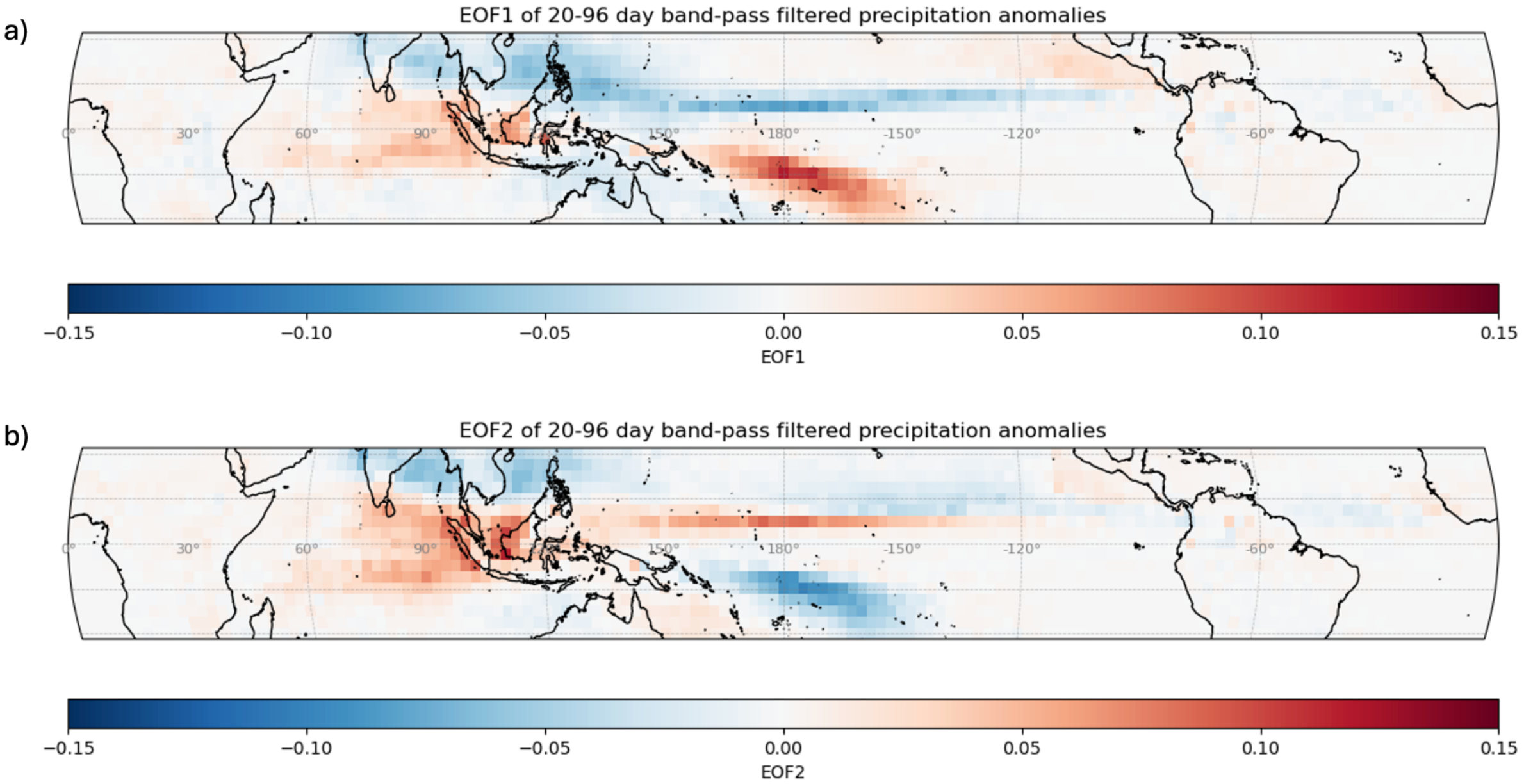

**Figure S3. EOFs of bandpassed tropical precipitation.** a) EOF1, and b) EOF2 derived from applying SVD to 20-96 day tropical Lanczos bandpassed MESACLIP precipitation. Filtered MESACLIP precip is projected onto these maps, leading to principal component time series, which are maximally correlated at lead times of 8 days.

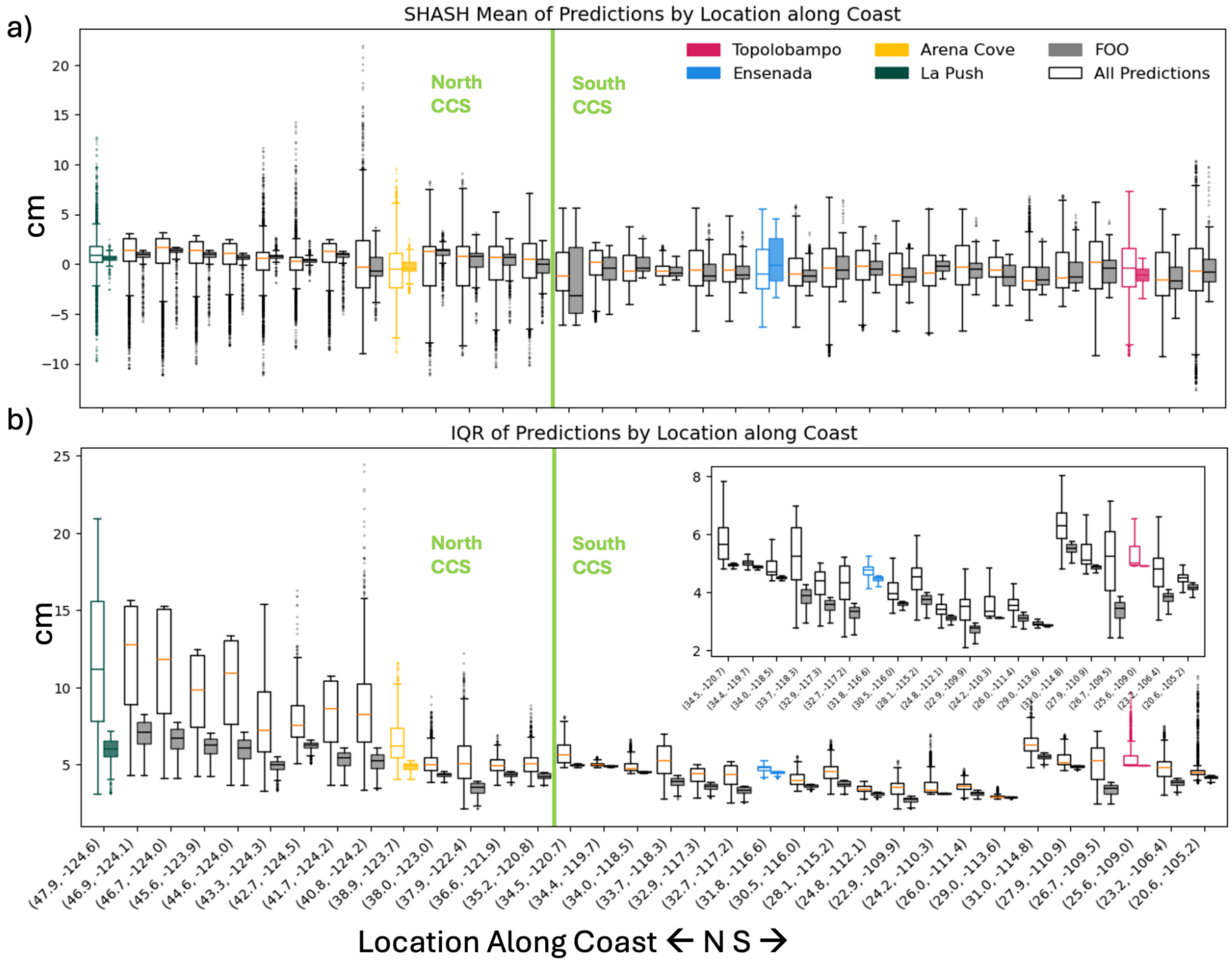

**Figure S4. Distributions of SHASH mean and spread by location in the CCS.** a) SHASH mean and b) SHASH interquartile ranges for CNN predictions over the test set. In both panels, empty boxes are the whole test set, and filled boxes are the forecasts of opportunity. Colored box and whisker plots represent the locations highlighted in Figure 1 of the main text. North and south CCS are separated by the thick green vertical line at latitude 34.5N

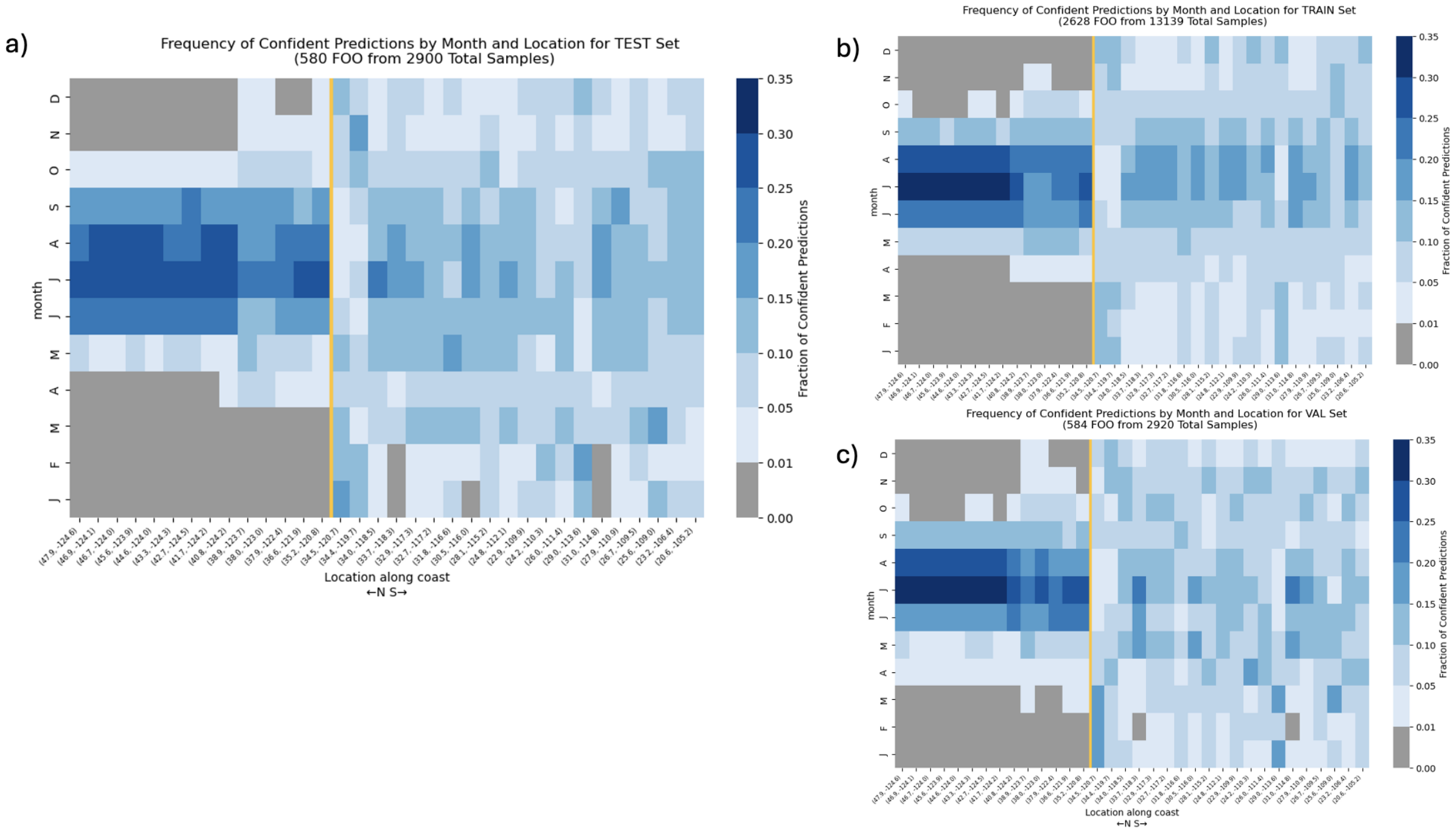

**Figure S5. Forecast of opportunity seasonal frequency.** As in Figure 2 but for a) test, b) train and c) validation sets respectively.

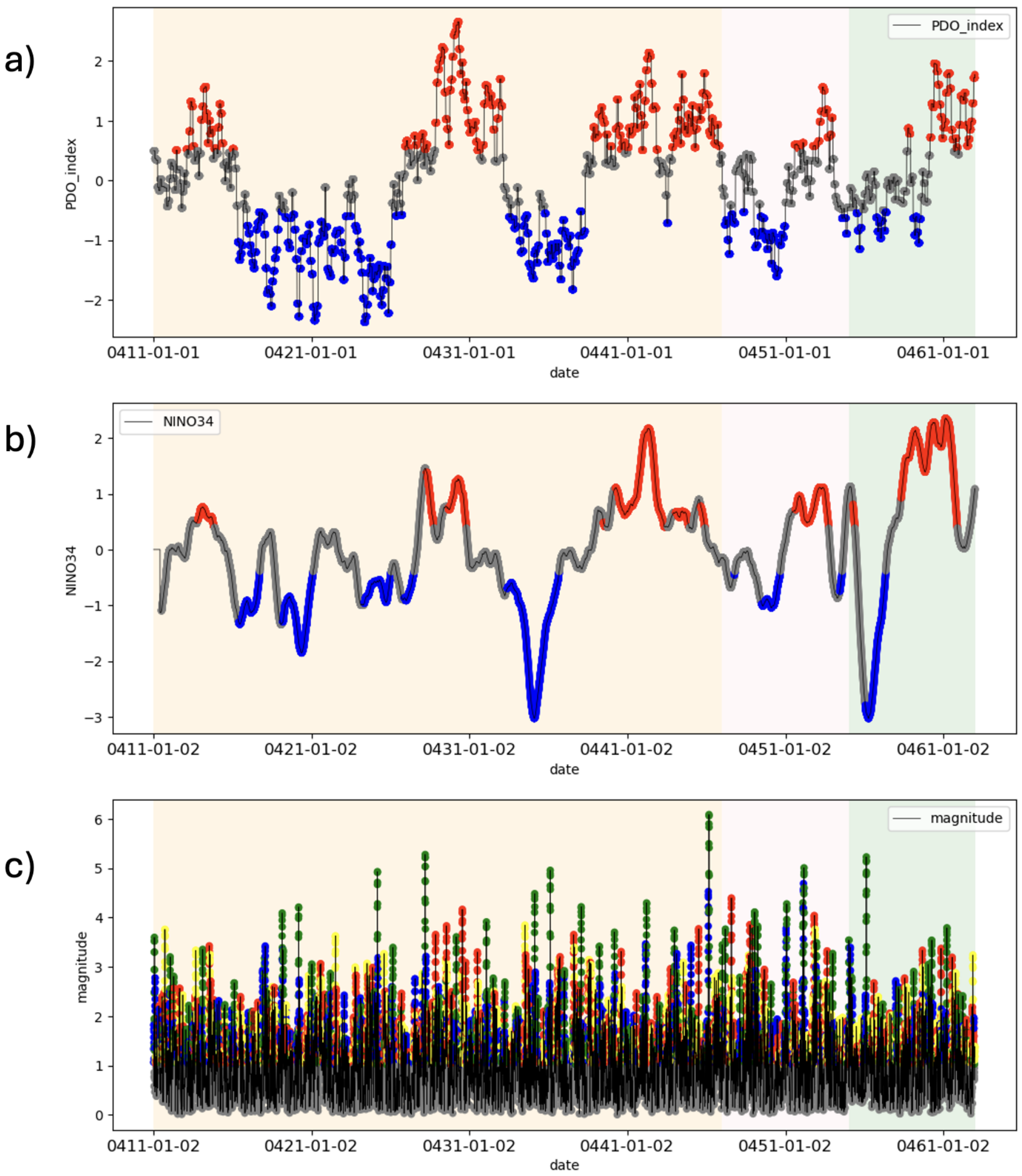

**Figure S6. Time series of MESACLIP-derived climate indices.** a) shows the PDO index with positive PDO events shaded red, negative PDO events shaded blue, and neutral PDO events shaded gray. b) shows the NINO34 index, with El Niño events shaded red, La Niña events shaded blue and neutral ENSO events shaded gray. c) shows the OMI index, with Phase81 shaded red, Phase23 shaded green, Phase45 shaded yellow, Phase67 shaded blue and neutral OMI shaded gray. The orange, pink, and green background shading in all panels delineates the training, validation, and test set respectively. Details of index computation are in main text.

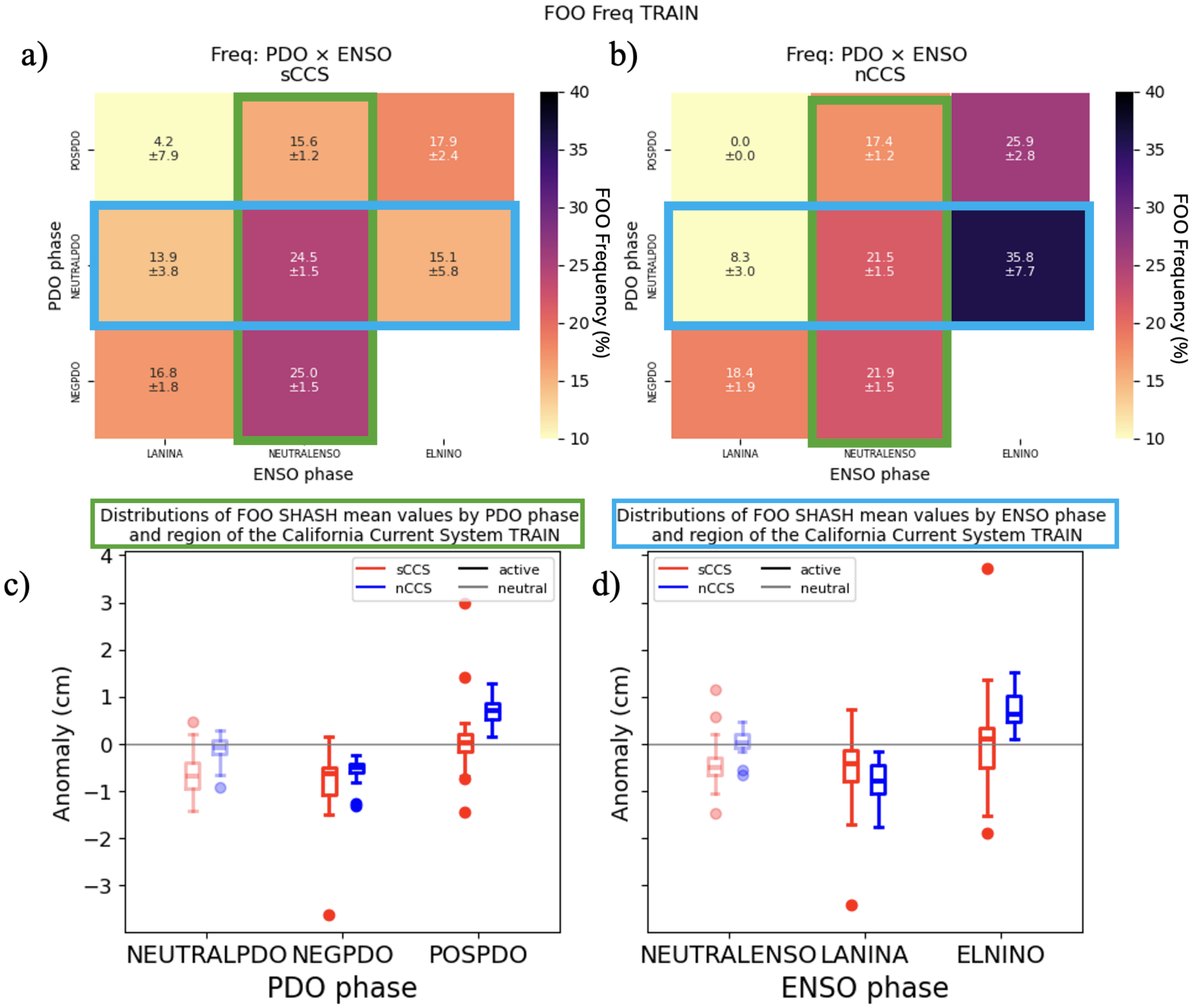

**Figure S7. Training set FOO frequency and mean anomaly binned by PDO and ENSO phase.** As in Figure 3, but for the training set only.

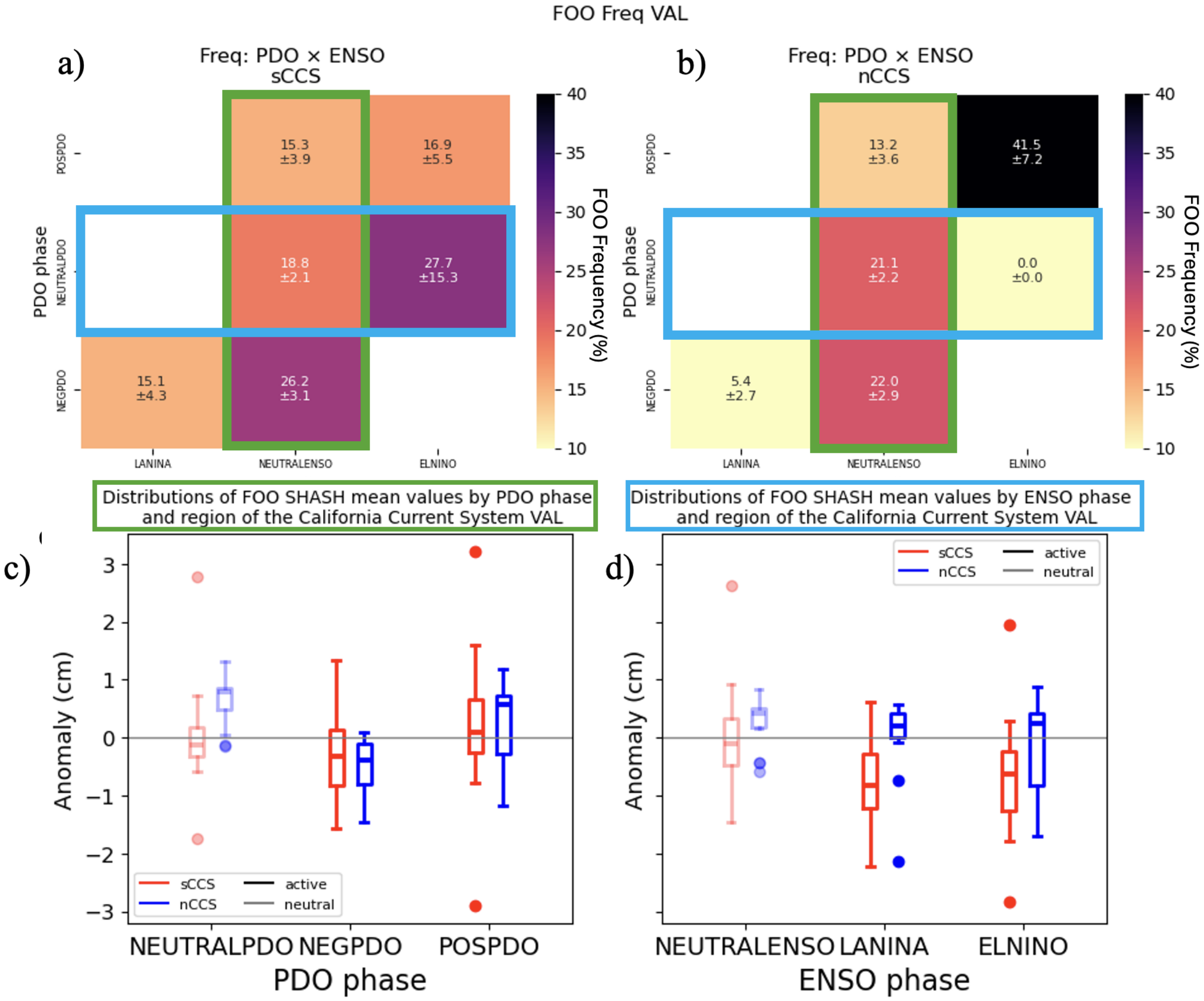

**Figure S8. Validation set FOO frequency and mean anomaly binned by PDO and ENSO phase.** As in Figure 3, but for the validation set only.

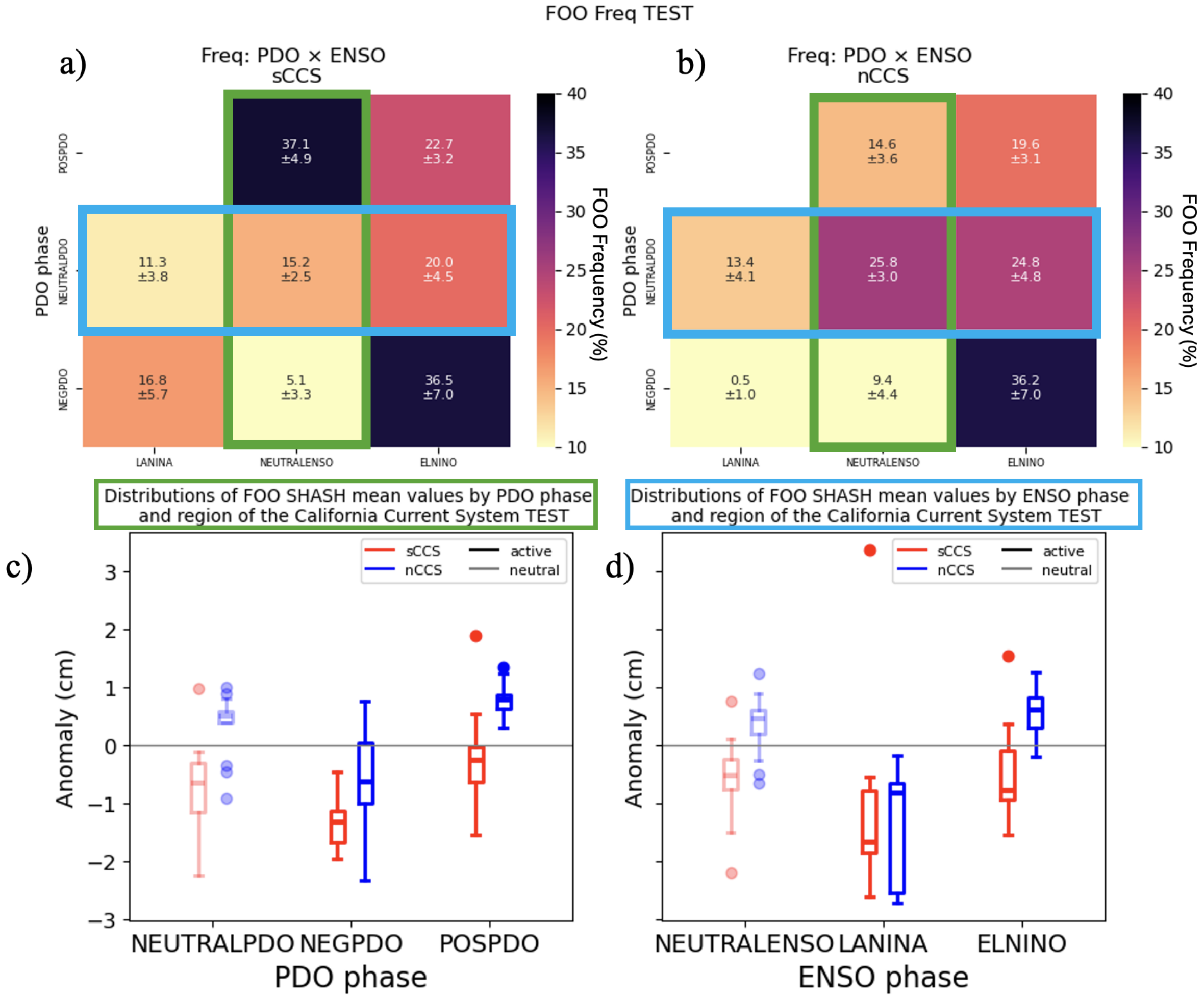

**Figure S9. Test set FOO frequency and mean anomaly binned by PDO and ENSO phase.** As in Figure 3, but for the test set only.

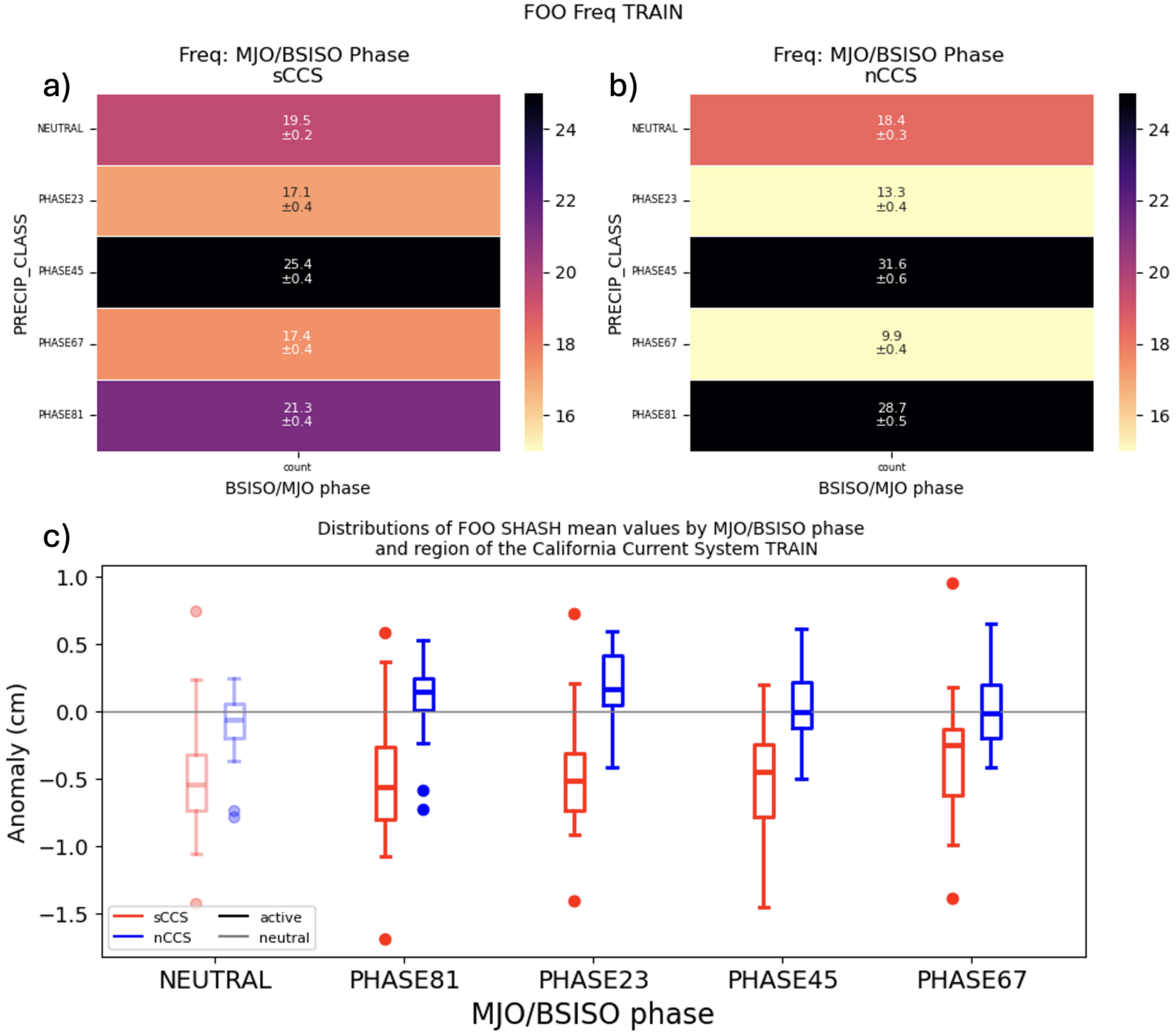

**Figure S10. Training set FOO frequency and mean anomaly binned by tropical ISO phase.** As in Figure 4, but for the training set only.

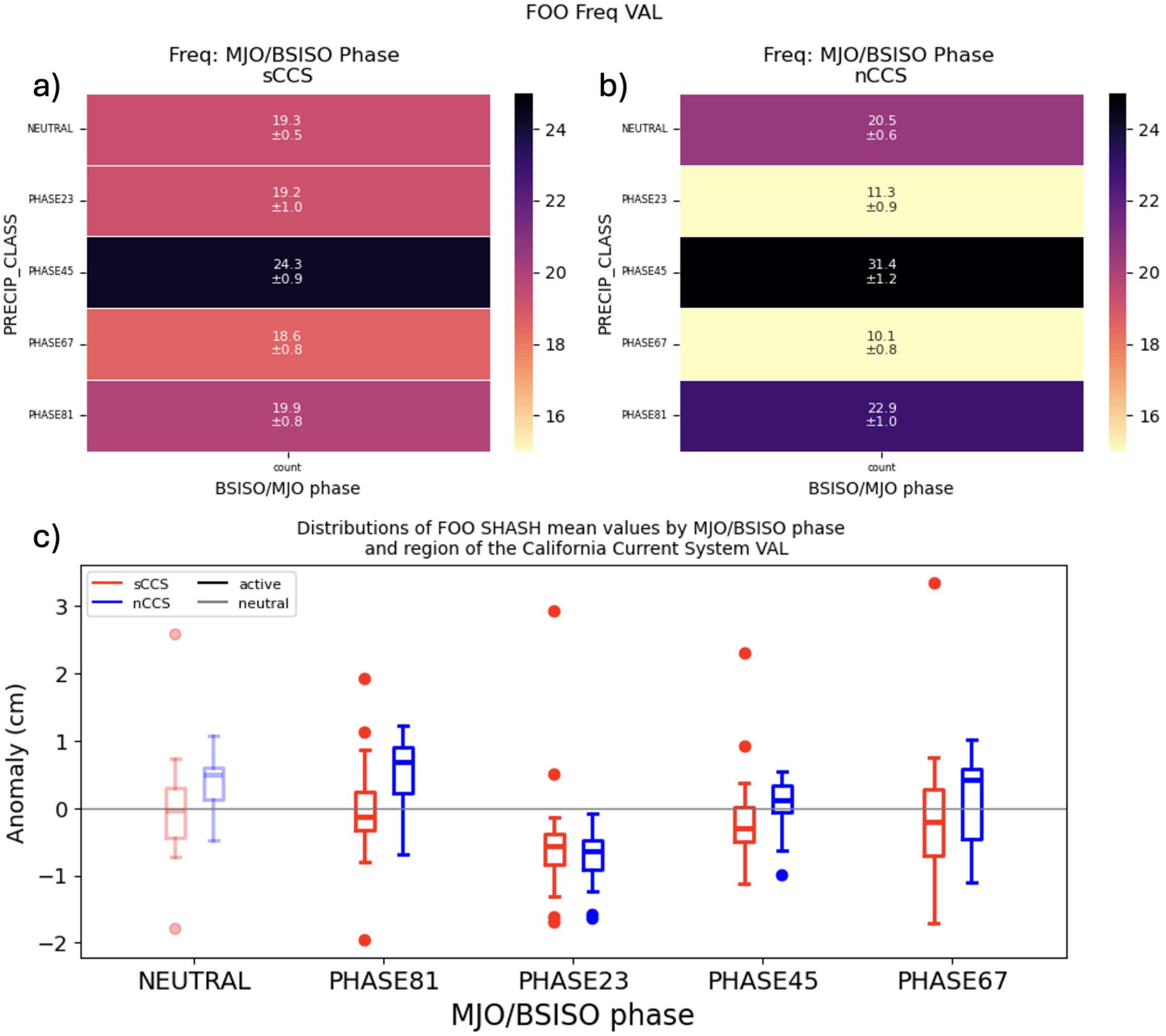

**Figure S11. Validation set FOO frequency and mean anomaly binned by tropical ISO phase.** As in Figure 4, but for the validation set only.

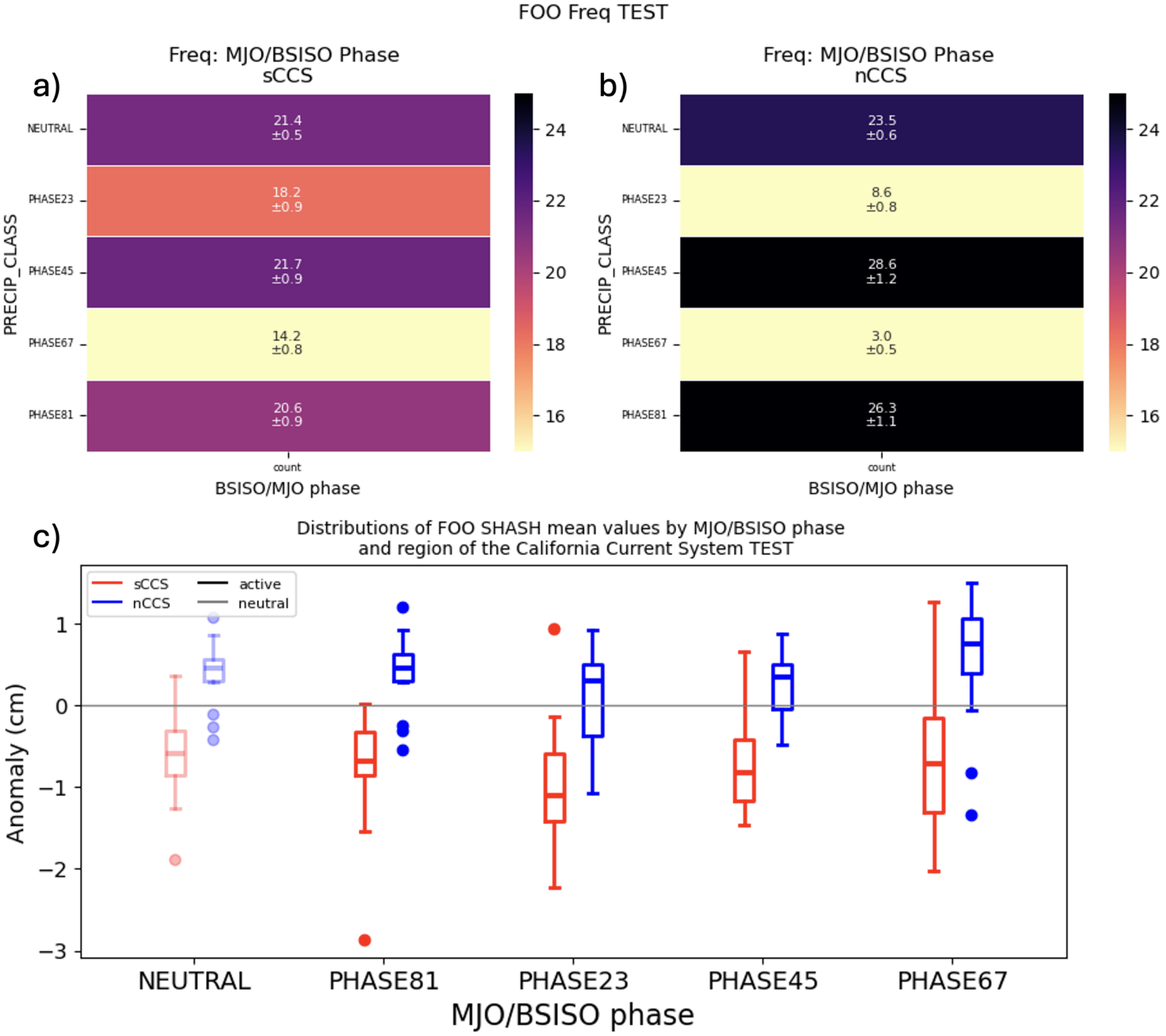

**Figure S12. Test set FOO frequency and mean anomaly binned by tropical ISO phase.** As in Figure 4, but for the test set only.

| Sweep # | Batch Size | Filter Size | High-res Kernel | Low-res Kernel | Learning Rate | Dropout |
|---|---|---|---|---|---|---|
| 0 | 32 | 16 | [7, 5, 5] | [5, 3, 3] | 1e-6 | 0.25 |
| 1 | 32 | 32 | [7, 5, 5] | [5, 3, 3] | 1e-6 | 0.25 |
| 2 | 32 | 16 | [7, 5, 5] | [5, 3, 3] | 1e-5 | 0.25 |
| 3 | 64 | 16 | [7, 5, 5] | [5, 3, 3] | 1e-5 | 0.25 |
| 4 | 64 | 32 | [9, 7, 7] | [7, 5, 5] | 1e-5 | 0.25 |
| 5 | 64 | 32 | [9, 7, 7] | [7, 5, 5] | 1e-5 | 0.50 |
| 6 | 128 | 64 | [7, 5, 5] | [5, 3, 3] | 1e-5 | 0.50 |
| 7 | 128 | 64 | [7, 5, 5] | [5, 3, 3] | 1e-5 | 0.50 |
| 8 | 64 | 32 | [9, 7, 7] | [7, 5, 5] | 1e-4 | 0.50 |
| 9 | 128 | 64 | [7, 5, 5] | [5, 3, 3] | 1e-4 | 0.50 |

**Table S1. Hyperparameter Sweep.** List of batch sizes, filter sizes, kernel sizes (2 channels), learning rates, and dropout rates. A detailed evaluation of hyperparameters is available in Thapa et al., (2026).